\documentclass[conference]{IEEEtran}
\IEEEoverridecommandlockouts
\usepackage{cite}
\usepackage{amsmath,amssymb,amsfonts}
\usepackage{algorithmic}
\usepackage{graphicx}
\usepackage{textcomp}
\usepackage{xcolor}
\usepackage{filecontents}

\def\BibTeX{{\rm B\kern-.05em{\sc i\kern-.025em b}\kern-.08em
    T\kern-.1667em\lower.7ex\hbox{E}\kern-.125emX}}
\begin{document}

\title{Text2Flowsheet: Generating DWSIM-Ready Flowsheets from Natural Language Descriptions}
% \thanks{Identify applicable funding agency here. If none, delete this.}
% }

\author{\IEEEauthorblockN{Suparshva Jain, Shubham Paliwal, Arushi Jain, Amit Sangroya, Monika Sharma}
\IEEEauthorblockA{
% \textit{dept. name of organization (of Aff.)} \\
\textit{Tata Consultancy Services Research}\\
New Delhi, India \\
\{suparshva.jain, shubham.p3, j.arushi, amit.sangroya, monika.sharma1\}@tcs.com}
% \and
% \IEEEauthorblockN{2\textsuperscript{nd} Given Name Surname}
% \IEEEauthorblockA{\textit{dept. name of organization (of Aff.)} \\
% \textit{name of organization (of Aff.)}\\
% City, Country \\
% email address or ORCID}
% \and
% \IEEEauthorblockN{3\textsuperscript{rd} Given Name Surname}
% \IEEEauthorblockA{\textit{dept. name of organization (of Aff.)} \\
% \textit{name of organization (of Aff.)}\\
% City, Country \\
% email address or ORCID}
% \and
% \IEEEauthorblockN{4\textsuperscript{th} Given Name Surname}
% \IEEEauthorblockA{\textit{dept. name of organization (of Aff.)} \\
% \textit{name of organization (of Aff.)}\\
% City, Country \\
% email address or ORCID}
% \and
% \IEEEauthorblockN{5\textsuperscript{th} Given Name Surname}
% \IEEEauthorblockA{\textit{dept. name of organization (of Aff.)} \\
% \textit{name of organization (of Aff.)}\\
% City, Country \\
% email address or ORCID}
% \and
% \IEEEauthorblockN{6\textsuperscript{th} Given Name Surname}
% \IEEEauthorblockA{\textit{dept. name of organization (of Aff.)} \\
% \textit{name of organization (of Aff.)}\\
% City, Country \\
% email address or ORCID}
}

\maketitle

\begin{abstract}
   Transforming natural language process descriptions into process flow diagrams (PFDs) can streamline engineering workflows, reduce design errors, and accelerate early-stage process development. We present \textit{Text2Flowsheet}, an interactive system that converts textual process specifications into DWSIM-compatible flowsheets, enabling seamless integration with simulation environments for further analysis. Given a process description, the system generates a structured flowsheet in which unit operations are connected via material streams, forming a simulation-ready process representation. Text2Flowsheet leverages a stepwise LLM-driven workflow combined with validation mechanisms to ensure structural consistency and simulator compatibility. We evaluate the system using structural similarity metrics and DWSIM import success rates, demonstrating robust performance across processes of varying complexity and showing that structured generation with validation improves usability over zero-shot approaches. By enabling engineers to iteratively refine flowsheets through natural language interaction, \textit{Text2Flowsheet} supports rapid prototyping, reduces manual effort, and integrates effectively into industrial process design workflows.\\
%   \textbf{DEMO Video Link}: \href{https://drive.google.com/drive/folders/1ThmArDTGrHx2Tl3mPKI3m37ACZ4bXxUP?usp=drive_link}{CLICK HERE}
   %We study the task of generating process flow diagrams (PFDs) from natural language descriptions for chemical engineering workflows. Given a textual process description, our goal is to produce a structured flowsheet in which unit operations are connected by material streams and can be converted into an artifact importable by DWSIM. We propose a stepwise LLM-based framework that decomposes generation into intermediate stages, including process interpretation, block flow diagram construction, unit operation realization, and validation-driven refinement. To evaluate this task, we use graph edit distance (GED) for structural similarity, and downstream DWSIM import success as a measure of practical utility. Our results show that stepwise generation improves over zero-shot prompting, while validation provides additional gains in graph validity and usability. Generated outputs achieve high rates of successful import into DWSIM, highlighting the potential of LLMs to support early-stage chemical process design and simulation setup.
\end{abstract}

\maketitle
\begin{figure*}[h]
  \centering
 \includegraphics[width=0.8\linewidth]{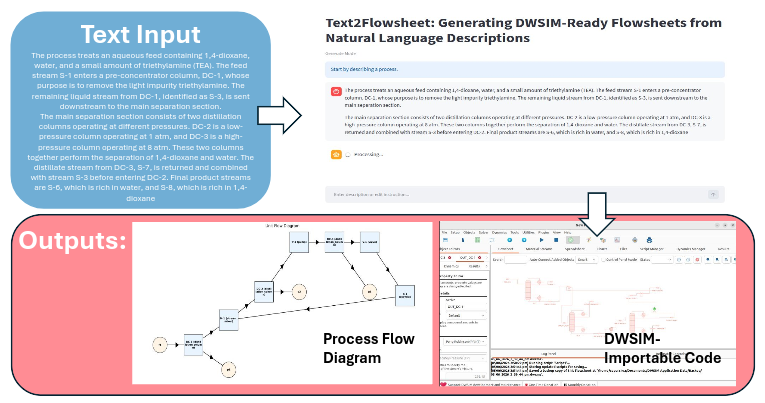}
  \caption{Text2Flowsheet: Overview of the Text2Flowsheet workflow. A textual process description is provided as input to the system, which interprets the process and generates a process flow diagram (PFD) along with DWSIM-importable simulation code. The outputs include a visual PFD representation and corresponding executable flowsheet code for further simulation.}
  \label{fig:intro_img}
%   \Description{A woman and a girl in white dresses sit in an open car.}
\end{figure*}

\section{Introduction}

Process Flow Diagrams (PFDs) are fundamental in chemical engineering, as they define the key unit operations and material flows underlying process design, simulation, and optimisation. However, converting textual process descriptions, such as those found in reports, design notes, or literature, into an initial flowsheet remains a manual, time-consuming, and error-prone task~\cite{flowsheet_autocorrection2023}. This translation step is especially important for process and simulation engineers, who often need to rapidly prototype flowsheets before specifying detailed operating conditions, thermodynamic models, and stream properties.

Large language models (LLMs) offer a promising avenue for automating this process by leveraging implicit information about feeds, products, recycle structures, and unit operations embedded in natural language. Nevertheless, flowsheet generation extends beyond conventional information extraction. It requires maintaining material continuity, adhering to chemically plausible process logic, and selecting appropriate unit operations. Moreover, because multiple flowsheet structures may satisfy the same process intent, the generated output must be structurally consistent and simulator-compatible rather than merely textually faithful.

In this work, we present \textbf{Text2Flowsheet}, an interactive workflow for generating initial PFDs directly from textual process descriptions using GPT-5. As shown in Figure~\ref{fig:intro_img}, the system takes a natural language process specification as input and produces a structured flowsheet skeleton that can be directly imported into DWSIM, enabling engineers to further define operating conditions, thermodynamic models, and stream properties. Rather than automating detailed process design, our goal is to accelerate early-stage flowsheet generation, reduce manual translation effort, and support iterative process prototyping.

A key design principle of Text2Flowsheet is to mirror the stepwise reasoning process followed by chemical engineers during flowsheet development, where process synthesis is often approached through hierarchical decisions, progressive refinement, and staged selection of processing units~\cite{douglas1985hierarchical,smith2016chemical,turton2018analysis}. Instead of generating a complete flowsheet in a single step, the proposed workflow decomposes the task into intermediate stages, including process interpretation, block flow construction, unit operation selection, and validation-driven refinement. The validation loop checks intermediate outputs against process-structure constraints, such as material continuity and simulator-compatible connectivity, before producing the final flowsheet. To assess the benefit of this structured reasoning process, we compare Text2Flowsheet against two alternatives: naive direct flowsheet generation using zero-shot prompting, and a stepwise generation method without validation. We evaluate these methods on a dataset of 205 DWSIM-derived flowsheets paired with textual descriptions of varying complexity. Our results show that stepwise generation significantly outperforms direct generation, while the validation loop provides additional improvements in structural correctness and practical usability.

To summarize, our key contributions are as follows:
\begin{itemize}
    \item We introduce \textbf{Text2Flowsheet}, an interactive natural-language-to-PFD workflow that converts textual process descriptions into structured, DWSIM-compatible flowsheets, where unit operations are represented as nodes and material streams as directed edges.
    \item We propose a stepwise LLM-driven generation framework that decomposes PFD synthesis into process interpretation, block flow diagram construction, and unit operation selection, and extends it with validation-driven refinement to enforce process-structure constraints.
    \item We evaluate generated flowsheets using both structural and practical criteria, including Graph Edit Distance, normalised graph similarity, and successful import into DWSIM, showing that stepwise generation improves over zero-shot prompting and that validation further enhances graph consistency and simulator usability.
\end{itemize}

% To summarize, our key contributions are as follows:
% \begin{itemize}
%     \item We introduce \textbf{Text2Flowsheet}, an interactive natural-language to PFD workflow that converts textual process descriptions into structured, DWSIM-compatible flowsheets, where unit operations are represented as nodes and material stream as directed edges.
%     \item We propose a stepwise LLM-driven generation framework that decomposes PFD synthesis into process interpretation, block flow diagram construction, and unit operation realization, and further extends it with validation-driven refinement to enforce process-structure constraints.
%     \item We evaluate generated flowsheets using both structural and practical criteria, including Graph Edit Distance, normalized graph similarity, and successful import into DWSIM, showing that step wise generation improves over zero-shot prompting and that validation further enhances graph consistency and simulator usability.
% \end{itemize}

\section{Related Works}
Recent advances have explored the use of LLMs, agentic workflows, and structured representations to address challenges in chemical process engineering. \textit{CeProAgents}~\cite{ceproagents2026} proposes a hierarchical multi-agent framework for automated process development, while broader studies highlight the growing role of foundation models in process design, simulation, optimisation, and scientific decision support~\cite{llm_chemical_engineering_review2025}. Closely related to our approach are natural language-driven systems for PFD and P\&ID generation, including agentic methods for automated P\&ID creation~\cite{agentic_pid2024} and \textit{AutoChemSchematic AI}~\cite{autochemschematic2025}, which integrate domain knowledge and simulator-in-the-loop validation.
Beyond generation systems, prior work has also focused on structured representations and correction mechanisms for process flowsheets. SFILES 2.0 introduces a compact textual representation for flowsheets~\cite{vogel2023sfiles}, while subsequent works leverage symbolic encodings and sequence models for flowsheet completion and synthesis~\cite{learning_from_flowsheets2022}. Complementary research on LLM-based flowsheet autocorrection addresses the identification and repair of structural inconsistencies in PFD and P\&ID representations~\cite{flowsheet_autocorrection2023}.
Despite these advances, existing methods often lack tight integration with simulation-ready environments and do not provide transparent intermediate representations for flowsheet construction. Recent efforts such as \textit{ChatP\&ID}~\cite{chatpid2026} employ GraphRAG for grounded interaction with existing diagram knowledge graphs, whereas our work focuses on the generative synthesis of new flowsheets directly from text. Additionally, systems such as \textit{SimuGen}~\cite{simugen2025} and \textit{MCP-SIM}~\cite{mcpsim2025} demonstrate that engineering model generation benefits from structured planning, validation, execution feedback, and iterative refinement.
Building on these insights, Text2Flowsheet integrates natural language parsing, structured flowsheet extraction, DWSIM-compatible code generation, rule-based validation, JSON-level difference inspection, and visual flowsheet rendering into a unified interactive workflow.

%\section{Methodology}

%The objective of this work is to generate an \emph{initial process flow diagram (PFD)} from a textual process description in a form that can be converted into an \emph{importable DWSIM flowsheet skeleton}. In the generated flowsheet, the major unit operations and material-stream connections are specified automatically, while process engineers remain responsible for defining operating conditions, thermodynamic models, stream compositions, and other simulation-specific parameters required for running the final simulation.

\section{Methodology}

\begin{figure*}[!h]
  \centering
 \includegraphics[width=0.8\linewidth]{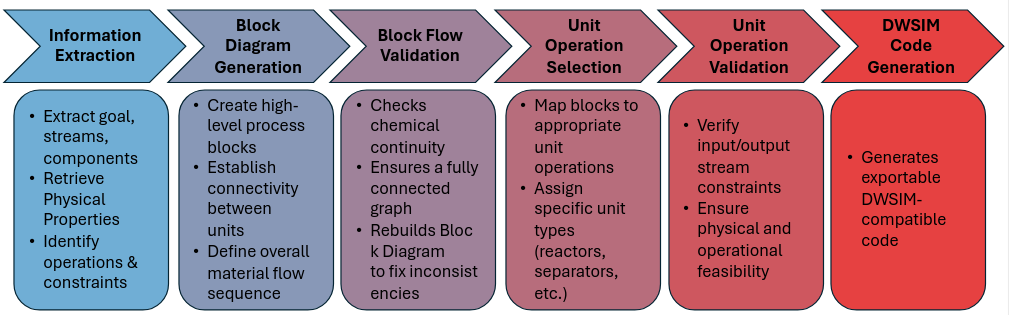}
  \caption{Stepwise Workflow with Validation loop}
  \label{fig:method_flow}
%   \Description{A woman and a girl in white dresses sit in an open car.}
\end{figure*}

We formulate text-to-flowsheet generation as a structured, multi-stage process inspired by the hierarchical nature of chemical process synthesis, where flowsheets are developed through successive refinement from high-level concepts to detailed designs~\cite{douglas1985hierarchical,smith2016chemical,turton2018analysis}. As shown in Figure~\ref{fig:method_flow}, our workflow progressively introduces structure, with the LLM supporting reasoning at each stage rather than directly generating a simulator-ready graph in a single step~\cite{simugen2025,mcpsim2025}.

The workflow consists of six stages: \emph{(i) information extraction}, \emph{(ii) block flow diagram (BFD) generation}, \emph{(iii) BFD validation}, \emph{(iv) unit operation selection}, \emph{(v) unit operation validation}, and \emph{(vi) DWSIM code generation}. In the \textbf{information extraction stage}, the system identifies key elements from the textual description, including the overall process objective, feed and product streams, chemical species, process constraints, and indications of relevant unit operations. When available, physical property information is also extracted, as it aids in reasoning about separation processes and enables more accurate tracing of material flow through the system.

In the \textbf{block diagram generation stage}, the process is represented using a small set of high-level functional blocks rather than simulator-specific equipment. For interpretability, the system maintains information about the chemical species present in the streams connecting these blocks. Each block is assigned to one of four categories: \textbf{SEP} (separation), \textbf{REACT} (reaction), \textbf{RECYC} (recycle), and \textbf{COND} (conditioning). The \textbf{REACT} category includes reactor models such as CSTR, PFR, Gibbs reactors, and conversion reactors. The \textbf{SEP} category includes separation unit operations such as distillation columns, shortcut columns, gas--liquid separators, decanters, and related separation equipment. The \textbf{RECYC} category corresponds to recycle operations, while \textbf{COND} includes unit operations that condition a stream by changing temperature or pressure, or by combining streams, such as heaters, coolers, heat exchangers, valves, compressors, and mixers. This abstraction reduces the structural search space while preserving the essential process logic needed to realize the described transformation.

The generated block flow diagram is subsequently passed to a \textbf{BFD validation stage}, where the system enforces \textbf{chemical continuity} by ensuring that chemicals do not appear or disappear arbitrarily across the process graph. This stage also verifies that the block diagram forms a connected material-flow structure; if inconsistencies are detected, the BFD is regenerated. Once a valid block-level representation is obtained, the workflow proceeds to \textbf{unit-operation selection}, mapping each abstract block to appropriate simulator-level unit operations.

Finally, the resulting process flow diagram undergoes \textbf{unit-operation validation}. At this stage, the system verifies that each selected unit satisfies the admissible input–output port constraints required by DWSIM. In other words, it ensures that the generated units are not only conceptually valid but also structurally compliant with simulator requirements. Only flowsheets that satisfy both block-level chemical continuity and unit-level connectivity constraints are accepted and translated into DWSIM-compatible code.

\section{Dataset: Text2Flowsheet-DS}

We construct \textbf{Text2Flowsheet-DS} from the DWSIM Completed Flowsheets repository~\cite{dwsim_flowsheets_2026}, collecting \textbf{269 process flowsheets} and their accompanying PDF documents. For each instance, we extract (i) the textual process description and (ii) the corresponding process graph from the DWSIM file, where \textbf{unit operations are nodes} and \textbf{material streams are directed edges}. This yields a paired dataset for text-to-flowsheet generation.

Because the descriptions vary substantially in the amount of process information they provide, we classify them into three levels of description quality. \textbf{Sparse} descriptions contain only essential information such as chemicals, feeds, products, and overall process intent, with little or no structural detail. \textbf{Moderate} descriptions specify some relevant unit operations or partial process structure. \textbf{Elaborate} descriptions specify more than 50\% of the unit operations and provide substantial structural or connectivity information.

We also stratify the dataset by \textbf{flowsheet complexity}, using the \textbf{number of unit operations} as a proxy: \textbf{Low} (0--5 units), \textbf{Medium} (6--11 units), and \textbf{High} (12 or more units). %The joint distribution of description quality and flowsheet complexity is shown in Figure~\ref{fig:dataset}.
Since the ground-truth flowsheets are extracted from simulator files, we further filter the dataset for physical consistency. Specifically, we verify \textbf{overall mass conservation} at both the \textbf{process level} and the \textbf{unit-operation level}, allowing a maximum error of \textbf{5\%}. Flowsheets failing these checks are excluded. After applying the mass-balance filter and retaining only instances with at least \textbf{Sparse}-level descriptions, the final dataset contains \textbf{205 process flow diagrams}.

% \begin{table}[ht]
%   \caption{Characterization of the Text2Flowsheet-DS Dataset by Textual Description and Process Complexity.}
%   \label{tab:dataset_characterization}
%   \begin{tabular}{ccl}
%     \toprule
%     \textbf{Category} & \textbf{Count} & \textbf{Percentage} \\
%     \midrule
%     Total processes & 205 & 100.0 \\
%     Sparse descriptions & 43 & 21.0 \\
%     Moderate descriptions & 79 & 38.5 \\
%     Elaborate descriptions & 83 & 40.5 \\
%     Low-complexity flowsheets (0--5) & 74 & 36.1 \\
%     Medium-complexity flowsheets (6--11) & 65 & 31.7 \\
%     High-complexity flowsheets (12+) & 66 & 32.2 \\
%     \bottomrule
%   \end{tabular}
% \end{table}

% \begin{figure}[h]
%   \centering
%  \includegraphics[width=\linewidth]{data_strat.png}
%   \caption{Joint Distribution of Flowsheet Complexity and Description Quality in the Text2Flowsheet-DS Dataset.}
%   \label{fig:dataset}
% %   \Description{A woman and a girl in white dresses sit in an open car.}
% \end{figure}

\section{Evaluation}
%Evaluating generated process flow diagrams is inherently challenging, as a single process description may admit multiple valid flowsheet realisations, and minor topological variations do not necessarily correspond to differences in process function. To address this, we evaluate generated graphs using a function-oriented abstraction in conjunction with graph edit distance (GED), ensuring that comparison emphasises the preservation of process structure rather than exact simulator-specific representations \cite{douglas1985hierarchical,smith2016chemical,turton2018analysis,gao2010survey}.\\
Evaluating generated PFDs is challenging, as multiple valid realisations may exist and minor topological differences do not imply functional changes. We therefore use function-oriented abstraction with graph edit distance (GED) to emphasise structural consistency over simulator-specific representations~\cite{douglas1985hierarchical,smith2016chemical,turton2018analysis,gao2010survey}.\\

\noindent \textbf{Abstraction}: % A direct one-to-one comparison of unit operations is overly restrictive, as different simulator objects may implement the same underlying process function. For example, a \emph{heater} and a \emph{heat exchanger} both perform stream conditioning, while a \emph{shortcut column} and a \emph{rigorous distillation column} both correspond to separation tasks, differing primarily in modelling fidelity rather than functional role. Accordingly, chemical process design is often described in terms of broad functional classes such as reactors, separators, mixers/splitters, and heat-transfer units rather than exact equipment identities~\cite{smith2016chemical,turton2018analysis}. To account for this, we abstract each unit operation into one of four functional categories prior to evaluation: \textbf{REACT} (reaction), \textbf{SEP} (separation), \textbf{COND} (conditioning, including heating, cooling, pressure adjustment, and mixing), and \textbf{RECYC} (recycle). This abstraction allows evaluation to focus on whether the generated flowsheet captures the essential processing structure of the reference process, rather than requiring an exact match of simulator-specific unit types.\\
A direct one-to-one comparison of unit operations is overly restrictive, as different simulator objects may serve the same process function (e.g., heaters vs. heat exchangers, shortcut column vs. rigorous columns). Process design is therefore typically expressed in terms of functional classes~\cite{smith2016chemical,turton2018analysis}. Accordingly, we abstract units into four categories: \textbf{REACT} (reaction), \textbf{SEP} (separation), \textbf{COND} (conditioning, including heating, cooling, pressure adjustment, and mixing), and \textbf{RECYC} (recycle) and evaluate whether the generated flowsheet captures the essential process structure rather than exact simulator-specific unit types.\\

\noindent \textbf{Graph Edit Distance (GED)}: %Given a generated flowsheet and its reference process flow diagram, we compare the corresponding graphs using \emph{graph edit distance} (GED), a standard error-tolerant graph matching measure that quantifies the minimum cost required to transform one graph into another~\cite{gao2010survey}. In our formulation, nodes represent abstracted unit-operation roles, while edges correspond to material-stream connections. Node substitutions incur zero cost when the corresponding units belong to the same functional class and a non-zero cost otherwise. Under this formulation, GED captures structural dissimilarity between flowsheets after functional abstraction, while remaining robust to variations in simulator-specific unit implementations.\\
We compare generated and reference flowsheets using graph edit distance (GED), an error-tolerant measure of the minimum cost required to transform one graph into another~\cite{gao2010survey}. Nodes represent abstracted unit-operation roles and edges represent material streams; node substitutions incur zero cost within the same functional class and a non-zero cost otherwise. This formulation captures structural differences while remaining robust to simulator-specific unit variations.\\

\noindent \textbf{Graph Similarity}: Since GED increases with graph size, the raw edit distance is not directly comparable across flowsheets of varying complexity. We therefore normalise GED into a similarity score in the range $[0,1]$, using the size of the ground-truth graph as a reference:
\[
\text{Graph Sim} = \max\!\left(0,\; 1 - \frac{\mathrm{GED}}{E_{gt} + N_{gt}}\right),
\]
where $E_{gt}$ and $N_{gt}$ is the number of edges and nodes in the ground-truth PFD, respectively. This normalisation removes dependence on graph size by evaluating similarity relative to the reference complexity; if the edit distance exceeds the ground-truth size, the score is clipped to zero. It therefore reflects how well the generated flowsheet preserves the essential processing structure, including the sequence of reaction, separation, conditioning, and recycle operations.

%This normalization removes the dependence of GED on graph size and evaluates the generated flowsheet relative to the structural complexity of the reference process. If the edit distance exceeds the size of the ground-truth graph, the generated flowsheet is deemed excessively dissimilar, and the similarity score is clipped to zero. From a process-design perspective, this metric reflects the extent to which the generated flowsheet preserves the essential processing structure of the reference, capturing how closely the sequence of reaction, separation, conditioning, and recycle operations is reproduced to transform the feed into the intended products.
%This normalization makes the score independent of the size of the generated graph and evaluates the generated flowsheet relative to the structural complexity of the reference process. If the edit distance exceeds the total size of the ground-truth graph, the generated graph is considered too far from the reference and the similarity is clipped to zero. Physically, this metric reflects the extent to which the generated flowsheet preserves the meaningful processing structure of the reference process, i.e., how closely the generated network reproduces the required sequence of reaction, separation, conditioning, and recycle operations needed to transform the feed into the intended products.

\section{Experiments}
\subsection{Experimental Setup}
%All experiments use \textbf{GPT-5} as the base large language model. For a fair comparison, all methods receive the same textual process description as input and are required to produce the same structured graph output, where \emph{unit operations are nodes} and \emph{material streams are directed edges}. The difference between methods lies only in the generation workflow.
All experiments use \textbf{GPT-5} as the base LLM model. For fair comparison, all methods take the same textual input and produce the same graph output, where \emph{unit operations are nodes} and \emph{material streams are directed edges}; they differ only in the generation workflow.

%We evaluate three systems. \textbf{Baseline} corresponds to \emph{zero-shot generation}, where GPT-5 generates the full process flow diagram in a single pass. \textbf{Stepwise Workflow} uses the same hierarchical generation pipeline as the proposed system, but removes the validation loops after block diagram generation and unit-operation selection. \textbf{Stepwise Workflow with Validation Loop} is the full proposed system, in which intermediate block diagrams are checked for chemical continuity and connectedness, and unit-level flowsheets are further checked for DWSIM-compatible input/output feasibility before acceptance.
We compare three settings: \textbf{Baseline} (zero-shot generation), \textbf{Stepwise Workflow} (hierarchical generation without validation), and \textbf{Stepwise + Validation} (full system with block-level continuity checks and unit-level DWSIM feasibility constraints).
%The generated flowsheets are evaluated against the corresponding ground-truth process graphs extracted from DWSIM. All reported results use the same evaluation protocol and compare the three systems using graph-based structural metrics and practical simulator importability. In addition to aggregate results, we stratify performance by \emph{flowsheet complexity} and \emph{description quality} in order to analyze where hierarchical generation and validation provide the greatest benefit.  
The generated flowsheets are evaluated against ground-truth graphs extracted from DWSIM using structural metrics and simulator importability. In addition to aggregate performance, we analyse results across \emph{flowsheet complexity} and \emph{description quality} to assess the impact of structured generation and validation.

\subsection{Overall Comparison Across Generation Methods}
%Table~\ref{tab:overall_performance_comparison} presents an aggregate comparison of the three generation methods. Both structured workflows outperform the baseline zero-shot approach. The stepwise workflow reduces GED from 19.88 to 12.63 and increases graph similarity from 0.2936 to 0.4255. Incorporating a validation loop yields further gains, achieving the best overall performance with a GED of 12.01 and a graph similarity of 0.5195. These results demonstrate that progressively introducing structure into the generation process improves flowsheet quality, while validation-guided refinement provides additional benefits beyond stepwise decomposition alone.
Table~\ref{tab:overall_performance_comparison} compares the three generation methods. Both structured workflows outperform zero-shot generation: the stepwise approach reduces GED (19.88$\rightarrow$12.63) and improves similarity (0.2936$\rightarrow$0.4255), while adding validation yields the best performance (GED 12.01, similarity 0.5195). These results demonstrate that progressively introducing structure into the generation process improves flowsheet quality, while validation-guided refinement provides additional benefits beyond stepwise decomposition alone.

\begin{table}[ht]
  \caption{Overall Performance Comparison}
  \begin{center}
  \label{tab:overall_performance_comparison}
  \begin{tabular}{|c|c|c|}
    \hline
    \textbf{Method} & \textbf{GED $\downarrow$} & \textbf{Graph Sim.\ $\uparrow$} \\
    \hline
    Baseline & 19.88 & 0.2936 \\
    Stepwise Workflow & 12.63 & 0.4255 \\
    Stepwise Workflow w/ Validation Loop & \textbf{12.01} & \textbf{0.5195} \\
    \hline
  \end{tabular}
  \end{center}
\end{table}

\subsection{Performance by Flowsheet Complexity}
%Table~\ref{tab:results_stratified_by_flowsheet_complexity} shows that all methods perform best on low-complexity flowsheets and degrade as complexity increases. The stepwise workflow with validation loop achieves the best results for low- and medium-complexity cases, with GED values of 3.74 and 6.46 and graph similarity values of 0.6017 and 0.6092, respectively. For high-complexity flowsheets, all methods perform substantially worse, with GED above 27 and graph similarity near 0.3.
Table~\ref{tab:results_stratified_by_flowsheet_complexity} shows that performance decreases with increasing flowsheet complexity. The validation-enhanced workflow performs best for low- and medium-complexity cases (GED 3.74/6.46, similarity 0.6017/0.6092), while all methods degrade significantly for high-complexity flowsheets (GED $>$27, similarity $\sim$0.3).

\begin{figure}[h]
  \centering
 \includegraphics[width=\linewidth]{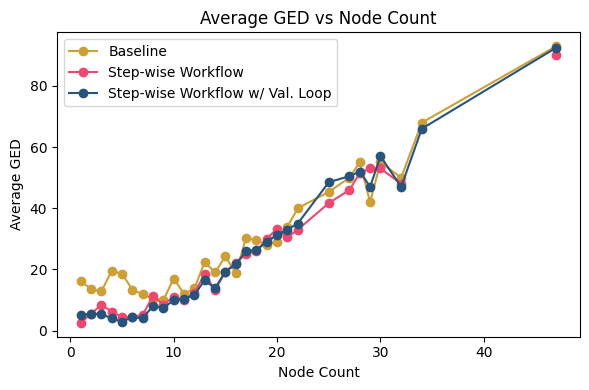}
  \caption{Average GED as a function of flowsheet size, measured by node count.}
  \label{img:ged_vs_count}
%   \Description{A woman and a girl in white dresses sit in an open car.}
\end{figure}

\begin{figure}[h]
  \centering
 \includegraphics[width=\linewidth]{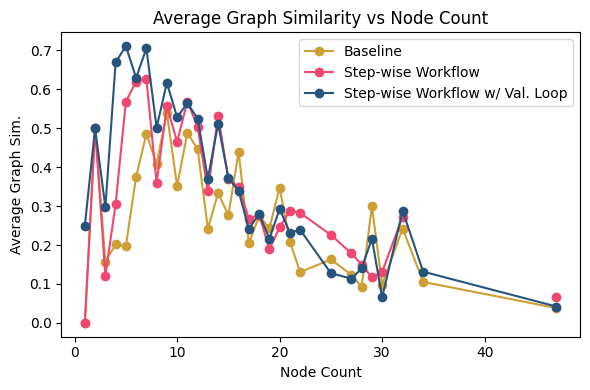}
  \caption{Average graph similarity as a function of flowsheet size, measured by node count.}
  \label{img:graph_sim_vs_count}
%   \Description{A woman and a girl in white dresses sit in an open car.}
\end{figure}

Figures~\ref{img:ged_vs_count} and~\ref{img:graph_sim_vs_count} show the same trend across increasing node counts. Average GED rises steadily with flowsheet size, while graph similarity declines. Across most graph sizes, both structured workflows outperform the baseline, with the validation-enhanced workflow generally performing best on low- and medium-complexity flowsheets. These results suggest that the primary challenge lies in synthesising larger graph structures correctly, rather than merely identifying unit operations from text.

\begin{table}[ht]
  \caption{Results Stratified by Flowsheet Complexity}
  \begin{center}
  \label{tab:results_stratified_by_flowsheet_complexity}
  \begin{tabular}{|c|c|l|l|}
    \hline
    \textbf{Complexity} & \textbf{Method} & \textbf{GED $\downarrow$} & \shortstack{\textbf{Graph}\\\textbf{Sim.\ $\uparrow$}} \\
    \hline
    Low & Baseline & 17.62 & 0.1871 \\
    Low & Stepwise Workflow & 5.43 & 0.3934 \\
    Low & Stepwise Workflow w/ Val. Loop & \textbf{3.74} & \textbf{0.6017} \\
    Medium & Baseline & 12.56 & 0.4338 \\
    Medium & Stepwise Workflow & 7.44 & 0.5520 \\
    Medium & Stepwise Workflow w/ Val. Loop & \textbf{6.46} & \textbf{0.6092} \\
    High & Baseline & 30.41 & 0.2800 \\
    High & Stepwise Workflow & \textbf{27.79} & \textbf{0.3266} \\
    High & Stepwise Workflow w/ Val. Loop & 28.17 & 0.3259 \\
    \hline
  \end{tabular}
  \end{center}
\end{table}

\subsection{Performance by Description Quality}
Table~\ref{tab:results_stratified_by_description_quality} summarizes performance across description levels. Structured workflows outperform the baseline across all settings, with the validation-enhanced variant achieving the best results for Sparse and Elaborate cases (GED 8.50/8.65, similarity 0.6382/0.5087). For Moderate descriptions, it yields the highest similarity (0.4677) with a marginally higher GED. Overall, richer descriptions improve performance, while validation is particularly beneficial under sparse, under-specified inputs.

%Table~\ref{tab:results_stratified_by_description_quality} summarises performance across different levels of description detail. The structured workflows consistently outperform the baseline across Sparse, Moderate, and Elaborate descriptions. The validation-enhanced workflow achieves the best overall results for Sparse and Elaborate descriptions, with GED values of 8.50 and 8.65 and graph similarity scores of 0.6382 and 0.5087, respectively.For Moderate descriptions, it attains the highest graph similarity (0.4677), although its GED is marginally higher than that of the stepwise workflow.

%These results indicate that richer descriptions improve generation quality, but that sparse descriptions also benefit substantially from structured generation. In particular, the validation loop appears most useful when the textual description does not fully determine the flowsheet and additional structural guidance is needed.
%These results indicate that richer descriptions lead to improved generation quality, although structured generation also provides substantial gains for sparse inputs. In particular, the validation loop is most beneficial when the textual description under-specifies the flowsheet, offering additional structural guidance in such cases.

\begin{table}[ht]
  \caption{Results Stratified by Description Quality}
  \begin{center}
  \label{tab:results_stratified_by_description_quality}
  \begin{tabular}{|c|c|l|l|}
    \hline
    \shortstack{\textbf{Description}\\\textbf{Quality}} & \textbf{Method} & \textbf{GED $\downarrow$} & \shortstack{\textbf{Graph}\\\textbf{Sim.\ $\uparrow$}} \\
    \hline
    Sparse & Baseline & 19.05 & 0.3293 \\
    Sparse & Stepwise Workflow & 10.59 & 0.4731 \\
    Sparse & Stepwise Workflow w/ Val. Loop & \textbf{8.50} & \textbf{0.6382} \\
    Moderate & Baseline & 26.52 & 0.2250 \\
    Moderate & Stepwise Workflow & \textbf{17.77} & \textbf{0.4007} \\
    Moderate & Stepwise Workflow w/ Val. Loop & 17.91 & 0.4677 \\
    Elaborate & Baseline & 14.53 & 0.3372 \\
    Elaborate & Stepwise Workflow & 9.21 & 0.4231 \\
    Elaborate & Stepwise Workflow w/ Val. Loop & \textbf{8.65} & \textbf{0.5087} \\
    \hline
  \end{tabular}
  \end{center}
\end{table}

\subsection{Joint Effect of Complexity and Description Quality}
Table~\ref{tab:stepwise_validation_complexity_description} provides a joint analysis by flowsheet complexity and description quality. The best performance is observed for low-complexity, moderate descriptions (GED 2.00, similarity 0.7892), followed by low-complexity sparse cases (GED 2.50, similarity 0.7422). In contrast, high-complexity flowsheets remain challenging across all settings, with the worst performance for sparse descriptions (GED 34.00). This suggests that flowsheet complexity is the primary source of difficulty, while richer descriptions partially mitigate this effect; validation is most effective for structurally manageable flowsheets with moderate guidance.

%Table~\ref{tab:stepwise_validation_complexity_description} provides a finer-grained view of the best-performing method by jointly stratifying flowsheets by complexity and description quality. The best performance is obtained for low-complexity, moderate descriptions, where GED is 2.00 and graph similarity reaches 0.7892. Low-complexity sparse descriptions also perform strongly, with GED 2.50 and graph similarity 0.7422. In contrast, high-complexity cases remain difficult across all description categories, with the worst result observed for high-complexity sparse descriptions (GED 34.00).

%This interaction analysis suggests that flowsheet complexity is the dominant source of difficulty, while richer textual descriptions partially mitigate that difficulty. The validation-enhanced workflow is therefore most effective when the target flowsheet is still structurally manageable and the description provides at least moderate guidance.

\begin{table}[ht]
  \caption{Stepwise Workflow w/ Val. Loop Results Stratified by Flowsheet Complexity and Description Quality}
  \begin{center}
  \label{tab:stepwise_validation_complexity_description}
  \begin{tabular}{|c|c|l|l|}
    \hline
    \textbf{Complexity} & \shortstack{\textbf{Description}\\ \textbf{Quality}} & \textbf{GED $\downarrow$} & \shortstack{\textbf{Graph}\\\textbf{Sim.\ $\uparrow$}} \\
    \hline
    Low & Sparse & 2.50 & 0.7422 \\
    Low & Moderate & 2.00 & 0.7892 \\
    Low & Elaborate & 5.00 & 0.4630 \\
    Medium & Sparse & 6.40 & 0.6027 \\
    Medium & Moderate & 7.50 & 0.5492 \\
    Medium & Elaborate & 5.61 & 0.6655 \\
    High & Sparse & 34.00 & 0.4123 \\
    High & Moderate & 30.23 & 0.2924 \\
    High & Elaborate & 21.69 & 0.3918 \\
    \hline
  \end{tabular}
  \end{center}
\end{table}

\subsection{Practical Utility: DWSIM Importability}
Table~\ref{tab:successful_imports_dwsim} evaluates simulator usability. The proportion of successfully imported flowsheets into DWSIM increases from 57\% (baseline) to 85\% (stepwise) and 88\% (stepwise+validation), showing that structured generation improves both structural quality and DWSIM compatibility, with validation providing additional gains.
%Table~\ref{tab:successful_imports_dwsim} evaluates whether the generated flowsheets remain useful beyond graph-level similarity metrics. The proportion of generated flowsheets that can be successfully imported into DWSIM increases from 57\% for the baseline to 85\% for the stepwise workflow and 88\% for the stepwise workflow with validation loop. This demonstrates that the benefits of structured generation are not limited to lower graph-edit distance, but also translate into more simulator-compatible flowsheet skeletons. Overall, the results show that stepwise generation improves both structural similarity and practical usability compared to zero-shot generation, while the addition of a validation loop provides a further, though smaller, improvement.

\begin{table}[!h]
  \caption{Successful Imports to DWSIM}
  \begin{center}
  \label{tab:successful_imports_dwsim}
  \begin{tabular}{|c|c|}
    \hline
    \textbf{Method} & \shortstack{\textbf{Successful Imports} \\ \textbf{to DWSIM (\%)}} \\
    \hline
    Baseline & 57 \\
    Stepwise Workflow & 85 \\
    Stepwise Workflow w/ Val. Loop & 88 \\
    \hline
  \end{tabular}
  \end{center}
\end{table}

\section{Conclusion}
We presented a study on generating initial process flow diagrams (PFDs) from textual descriptions using GPT-5, comparing zero-shot, stepwise, and validation-enhanced workflows on DWSIM-derived flowsheets. Our results show that structured generation significantly outperforms zero-shot approaches, with validation providing additional gains in both graph-based similarity and DWSIM importability. Improvements are most pronounced for low- and medium-complexity flowsheets, while high-complexity cases remain challenging.

These findings highlight the effectiveness of decomposing text-to-flowsheet synthesis into intermediate design stages for producing simulator-compatible process structures. Future work will focus on strengthening validation criteria, improving performance on complex flowsheets, and advancing toward reliable automatic initialisation of simulation-ready process models.
%This work studies the generation of initial process flow diagrams from textual process descriptions using GPT-5. We compare one-shot generation, a stepwise workflow, and a stepwise workflow with a validation loop on a dataset of DWSIM-derived process flowsheets. The results show that structured generation substantially improves over direct one-shot generation, and that adding a validation loop provides a further improvement in both graph-based similarity and practical DWSIM importability. In particular, the largest gains are observed for low- and medium-complexity flowsheets, while high-complexity cases remain challenging. These findings suggest that decomposing text-to-flowsheet synthesis into intermediate design stages is a practical and effective strategy for generating simulator-compatible process structures. Future work will focus on strengthening validation criteria, improving performance on high-complexity flowsheets, and extending the approach toward more reliable automatic initialization of simulation-ready process models.

\bibliographystyle{IEEEtran}
\bibliography{reference}
 
% \vspace{12pt}
% \color{red}
% IEEE conference templates contain guidance text for composing and formatting conference papers. Please ensure that all template text is removed from your conference paper prior to submission to the conference. Failure to remove the template text from your paper may result in your paper not being published.

\end{document}